\documentclass[11pt]{article}
\usepackage[margin=1in]{geometry}
\usepackage[T1]{fontenc}
\usepackage{lmodern}
\usepackage{amsmath,amssymb}
\usepackage{graphicx}
\usepackage[round]{natbib}
\setcitestyle{comma,aysep={}}
\usepackage{url}
\usepackage[hidelinks]{hyperref}

\title{Integrating Surface Observations and Numerical Weather Prediction Guidance for Wind Gust Nowcasting Using a Tabular Foundation Model}

\author{%
Chau-Lam Yu$^{1,2,*}$, Harish Baki$^{1,3}$, and Sukanta Basu$^{1,4}$\\[1ex]
{\small $^1$Atmospheric Sciences Research Center, University at Albany, New York, USA}\\
{\small $^2$Department of Atmospheric and Environmental Sciences, University at Albany, Albany, NY, USA}\\
{\small $^3$Plant and Environmental Sciences, New Mexico State University, Las Cruces, New Mexico, USA}\\
{\small $^4$Department of Environmental \& Sustainable Engineering, University at Albany, New York, USA}\\[1ex]
{\small $^*$Corresponding author: Chau-Lam Yu, \href{mailto:cyu7@albany.edu}{cyu7@albany.edu}}%
}
\date{}

\begin{document}

\maketitle

\begin{abstract}
Nowcasting of extreme convective wind gusts remains challenging because of their rapid evolution and highly localized occurrence. Existing approaches generally rely on two complementary sources of predictability: recent surface observations, which capture the local atmospheric boundary layer conditions, and numerical weather prediction (NWP) forecasts, which provide forward-looking guidance on the mesoscale and synoptic-scale evolution of the atmosphere.

In this study, we develop a hybrid wind gust nowcasting framework based on the Tabular Prior-data Fitted Network (TabPFN), a pretrained foundation model for tabular
prediction. The framework utilizes near-surface observations from the New York State Mesonet (NYSM) in conjunction with archived forecasts from the High-Resolution Rapid
Refresh (HRRR) model. To account for spatial variability, we further augment the predictors with neighborhood-based lagged cross-correlations derived from historical NYSM
observations. We evaluate the framework against four baselines: (i) persistence, (ii) raw HRRR gust potential, (iii) TabPFN-based statistical postprocessing of HRRR
guidance, and (iv) TabPFN-based prediction using NYSM observations alone. Backtesting results show that the hybrid framework outperforms all four baselines over the entire
six-hour forecast horizon and better captures the spatiotemporal evolution of extreme wind gust events. 

Feature importance analysis reveals a gradual shift in predictor
importance with forecast lead time. Recent surface observations dominate the short-lead predictions, whereas HRRR-derived predictors become increasingly important beyond
approximately 2-3 hours and eventually dominate. These findings demonstrate the promise of pretrained tabular foundation models as computationally efficient tools for wind
gust nowcasting, because they can integrate the complementary sources of predictability from recent observations and NWP guidance.

\end{abstract}


\section{Introduction}

Extreme wind gusts are among the most damaging severe weather-related hazards because of their localized occurrence, rapid evolution, and destructive surface winds \citep{kolendowiczConvectiveNonconvectiveWind2016, asr-15-159-2018, WANG2020104198, zhangTGNetIntelligentIdentification2025}. They pose substantial risks to aviation, ground transportation, power infrastructure, and public safety \citep{kolendowiczConvectiveNonconvectiveWind2016, mohrStatisticalCharacteristicsConvective2017, yangEnvironmentalCharacteristicsSevere2017, xiaoConvectivegustNowcastingBased2023a}. However, accurately predicting the timing, location, and intensity of convective wind gusts remains challenging because of the highly nonlinear and multiscale nature of deep convection and the short time scales involved \citep{liNewApproachNowcasting2026a}. 

Operational wind gust forecasting has traditionally followed three paradigms. The first paradigm relies on recent observations to predict the future evolution of gusts through persistence and statistical methods. Early studies utilized statistical regression and classification techniques to predict gust occurrence or magnitude from observations and model-derived predictors \citep{NeuralNetworkClassifiersforLocalWindPrediction,StatisticalModelingofDownslopeWindstormsinBoulderColorado}. Subsequent studies incorporated machine-learning methods, such as support vector machine, decision trees, random forests, and neural networks \citep{SALLIS20111337,yangThunderstormGaleIdentification2018,CoburnPryor2022,CoburnJacobArnheimJulianPryor2022}. More recently, deep-learning approaches have extended point-wise time-series nowcasting to spatial gust prediction \citep{xiaoConvectivegustNowcastingBased2023a,liuDeepLearningApproach2024a}. Although effective at short lead times, their skill generally decreases below climatology at lead times of approximately 5–6 hours \citep{ForecastingPeakWindGust}.
  
The second paradigm relies on convection-permitting NWP models, which provide forward-looking estimates of wind gusts by relating the resolved atmospheric flow to subgrid-scale gustiness through model-specific parameterizations \citep{Benjamin_etal_2020, Fovell_Gallagher_2022, ECMWF2023}. For example, the Integrated Forecasting System (IFS) of the European Centre for Medium-Range Weather Forecasts (ECMWF) parameterizes 10-m wind gusts by adding a turbulence-related contribution to the resolved wind, based on surface friction velocity, atmospheric stability, and low-level vertical wind shear \citep{ECMWF2023}. In contrast, the High-Resolution Rapid Refresh (HRRR) model diagnoses 10-m gust potential by estimating the maximum excess wind speed above the 10-m wind from the resolved boundary-layer wind profile \citep{Benjamin_etal_2020}. Despite providing valuable information on atmospheric evolution, these approaches can produce substantial gust errors in magnitude, location, and timing because of limitations in model physics, spatial resolution, and forecast representation \citep{Fovell_Gallagher_2022, collinsForecastingHighWind2024}. 

Statistical postprocessing has therefore become an established approach for correcting systematic NWP errors by learning the relationships between historical forecasts and observations. Existing methods range from regression and ensemble calibration \citep{Gneiting_etal_2005, Schaeybroeck_Vannitsem_2015, Vannitsem2018, Vannitsem_etal_2021} to more flexible machine-learning approaches, including tree-based and neural-network models \citep{Taillardat_et_al_2016, Messner_etal_2017, Rasp_Lerch_2018, Bremnes_2020, Schulz_and_Lerch_2022}. In the case of wind gusts, previous studies have demonstrated that statistical postprocessing can substantially improve NWP forecasts, particularly when additional meteorological predictors are incorporated \citep{Schulz_and_Lerch_2022}. However, challenges remain for events associated with specific mesoscale structures and gust-generation mechanisms \citep{Pantillon_etal_2018}. More recently, tree-based machine-learning methods have also been used to estimate wind gust from NWP forecasts and reanalysis \citep{wes-8-1533-2023, JahanCerraiAstitha_2024, HietaLeilaPartio2025}.

The aforementioned paradigms provide complementary sources of predictability. Recent observations provide an accurate depiction of the current boundary-layer state, whereas NWP forecasts offer forward-looking information about the atmospheric evolution. In addition, previous studies have demonstrated the value of incorporating observations from nearby stations to improve short-term wind-speed forecasts \citep{BAILE2023125644}. This motivates incorporating neighboring-station observations into wind-gust nowcasting. Thus, a natural approach is to integrate these complementary sources of predictability within a single forecasting framework that can exploit information across different predictor types, spatial scales, and temporal scales.
   
In this study, we formulate this integration as a heterogeneous tabular machine-learning problem. Recent surface observations from the target and neighboring stations are combined with NWP-derived predictors to predict future wind gusts. This representation accommodates predictors that differ in physical source, spatial location, and temporal relationship to the forecast target, without requiring a specialized spatiotemporal architecture. For the underlying machine-learning model, we employ the Tabular Prior-data Fitted Network (TabPFN; \citealp{mullerTransformersCanBayesian2022, hollmannTabPFNTransformerThat2023}), one of the best-performing tabular foundation models to date \citep{NEURIPS2025_1697e3fb}. By tailoring the in-context samples to represent both nominal and extreme gusts, we mitigate the data imbalance problem while allowing TabPFN to learn the relationships between the forecast target and the heterogeneous observational and model-derived predictors.

The remainder of this paper is organized as follows. Section~\ref{sec:data} describes the datasets, Section~\ref{sec:methodology} the methodology, Section~\ref{sec:results} evaluates the model performance, Section~\ref{sec:feature-attribution} the feature attribution,  Section~\ref{sec:downstream_applications} a downstream application, and Section~\ref{sec:conclusions} the conclusions.
  
\section{Observational and NWP datasets}
\label{sec:data}

\subsection{New York State Mesonet observations}

Surface observations of 10-m wind-gust magnitude and wind direction were obtained at 5-min intervals from the standard network of the New York State Mesonet (NYSM, \cite{NewYorkStateMesonet}). The standard network comprises 126 stations, of which 122 were utilized in this study for the period 2021–2023 (2021–2022 for in-context learning and 2023 for testing). With an average station spacing of approximately 30 km, the network provides excellent coverage for detecting and tracking mesoscale weather phenomena.
  
\subsection{HRRR forecast guidance}

The NWP guidance was obtained from the High-Resolution Rapid Refresh (HRRR) model. HRRR provides forecasts of 10-m wind-gust potential at 15-min intervals. This diagnostic estimates the maximum potential 10-m gust as the maximum excess wind speed above the 10-m wind, derived from the resolved boundary-layer wind profile \citep{Benjamin_etal_2020}.
  
\section{Methodology}
\label{sec:methodology}

\subsection{Feature engineering}
\label{sec:features}

\citet{BAILE2023125644} demonstrated the value of observations from surrounding stations for short-term wind-speed nowcasting. Building upon their insights, we include wind-gust observations from 20 neighboring stations for each target station. Neighboring stations are selected using pairwise Pearson correlations of the 2021–2022 wind-gust records from all 122 NYSM stations, calculated at lags of 0–1, 1–2, 2–4, and 4–6 h. For each target station, the 20 neighboring stations are then selected sequentially over the four time lags by adding five additional stations that exhibit the highest correlation with the target station. An example of the lagged correlations and the selected
neighboring stations is provided in Figure~\ref{S1} of the Supplementary Material.

To construct the observational predictors, the preceding 6 h of observations at each station were compressed into 18 features. These include 12 observations from the most recent hour at the native 5-min resolution and six hourly maxima covering the preceding 6 h. Applying this representation to the target station and its 20 selected neighbors yielded 21 × 18 = 378 wind-gust features. In addition, the sine and cosine transformations of the wind direction at the target station add 36 features, which brings the total to 414 observational predictors. Finally, the latitude and longitude of the target station and the sine and cosine transformations of the day of year and hour of day bring the total number of NYSM-only predictors to 420.

Similarly, the HRRR predictors include the gust potential forecast at the native 15-min resolution at the target station and its 10 nearest neighboring stations. They also include the sine and cosine of the wind direction at the target station. For each NYSM station, the nearest HRRR grid point is used. These 13 variables (11 gust series and 2 wind-direction components) at 25 forecast times (0--6 h at 15-min intervals, including the initialization time) and the time and spatial encoding give 13 × 25 + 6 = 331 predictors.

\subsection{TabPFN framework}

For 6-h wind-gust nowcasting, we employ version 3 of TabPFN (henceforth TabPFN v3, \citealp{grinsztajn2026tabpfn3technicalreport}), a transformer-based foundation model for structured tabular prediction that is pretrained on millions of synthetic tabular datasets. Given a new dataset, the pretrained model treats the in-context learning samples as evidence and directly infers the predictive distribution for unseen samples through a single forward pass. In other words, it adapts rapidly to a new task without gradient-based training.

We designed three TabPFN configurations to evaluate the contributions of observational and NWP information. \textbf{TabPFN-NYSM} uses the preceding 6 h of NYSM wind-gust magnitude and direction at the target station, gust magnitude at the 20 selected neighboring stations, as well as station location and temporal encoding. \textbf{TabPFN-HRRR} uses the 6-h HRRR gust-potential forecasts at the target and 10 geographically nearest neighboring stations, together with station location and temporal encoding, to evaluate statistical postprocessing of NWP guidance. \textbf{TabPFN-Hybrid} combines NYSM observations and HRRR forecasts, which allows the model to exploit both recent observations and forward-looking NWP guidance.

\begin{figure}
 \centering
        \includegraphics[width=0.9\textwidth]{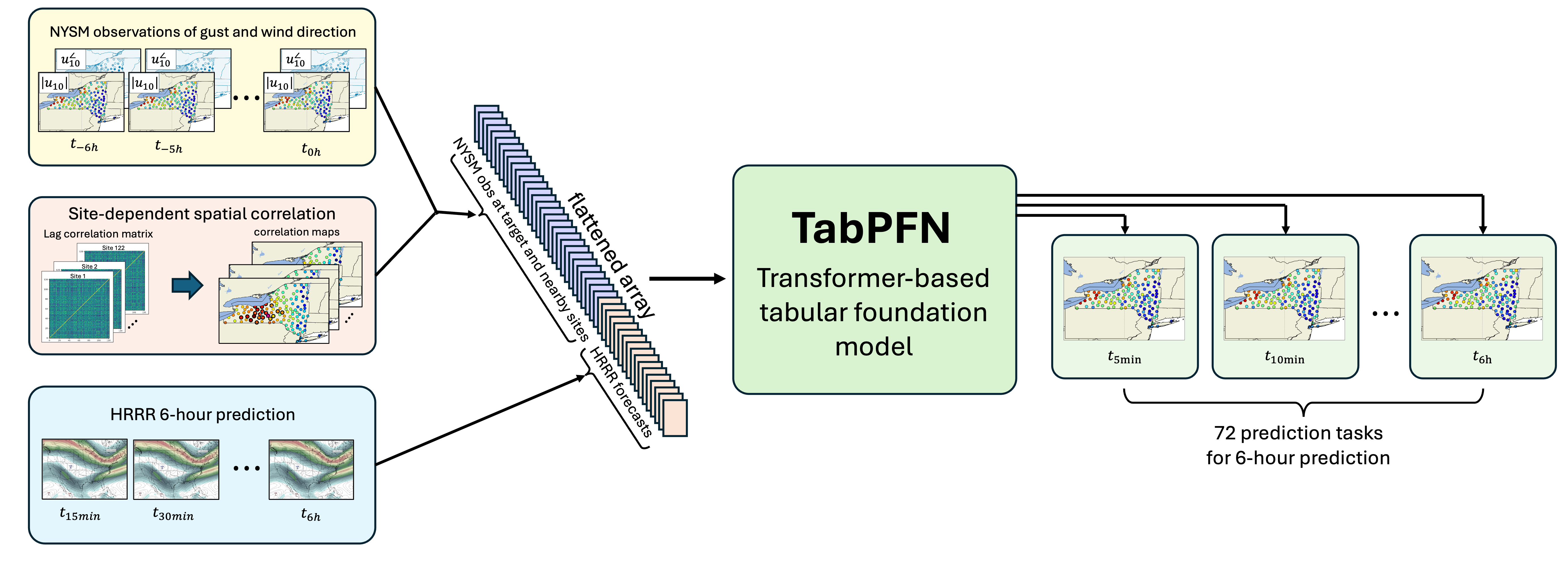}
 \caption{Schematic of the TabPFN-Hybrid configuration.}
\label{fig0}
\end{figure}

For each forecast lead time, a separate TabPFN model is fitted with the corresponding observed wind gust as the prediction target. Thus, the 6-h nowcasting system comprises 72 independent prediction tasks at 5-min intervals:
\begin{equation}
\widehat{G}(t_0+k\Delta t)
=
f_k\left(\mathbf{X}_{i,t_0}\right),
\qquad
k=1,2,\ldots,72,
\end{equation}
where \(f_k\) denotes the TabPFN model for the \(k\)-step ahead forecast, \(\widehat{G}\) is the predicted wind gust, \(\Delta t = 5\)~min, and \(\mathbf{X}_{i,t_0}\) is the predictor vector at station \(i\) at initialization time \(t_0\):
\begin{equation}
\begin{aligned}
\mathbf{X}_{i,t_0}
= \big[
&\mathbf{G}_{i,i'}^{\mathrm{NYSM}}(t_0-6h:t_0),
\mathbf{D}_i^{\mathrm{NYSM}}(t_0-6h:t_0),\\
&\widetilde{\mathbf{G}}_{i,i^*}^{\mathrm{HRRR}}(t_0:t_0+6h),
\widetilde{\mathbf{D}}_i^{\mathrm{HRRR}}(t_0:t_0+6h),\\
&\mathbf{z}_i,
\mathbf{e}(t_0)
\big].
\end{aligned}
\end{equation}
Here, \(\mathbf{G}_{i,i'}^{\mathrm{NYSM}}\) contains the observed gust magnitude at the target station \(i\) and its 20 neighboring stations \(i'\), selected based on lagged Pearson correlation. Similarly, \(\mathbf{\widetilde{G}}_{i,i^*}^{\mathrm{HRRR}}\) contains the HRRR gust-potential forecasts at the target station and its 10 nearest neighboring stations \(i^*\). The terms \(\mathbf{D}_i^{\mathrm{NYSM}}\) and \(\mathbf{\widetilde{D}}_i^{\mathrm{HRRR}}\) contain the sine and cosine of the observed and predicted mean wind direction at the target site. Last, \(\mathbf{z}_i\) contains the target-station latitude and longitude, and \(\mathbf{e}(t_0)\) contains the sine and cosine transformations of the day of year and hour of day at the initialization time. The overall workflow is summarized in Figure~\ref{fig0}, using TabPFN-Hybrid as an example.

\subsection{In-context learning and sample selection}
\label{sec:incontext}

Each TabPFN configuration was fitted using 17498 randomly selected in-context samples from 122 stations during 2021–2022 and evaluated on 5000 random samples from 2023. To better represent rare extreme gusts, the in-context dataset was stratified by maximum gust magnitude. Of these samples, 14583 had maximum gusts below 16 m~s$^{-1}$, while the remaining 2915 samples were drawn approximately uniformly from the upper tail at every 2 m~s$^{-1}$ bin from 16 m~s$^{-1}$ to above 22 m~s$^{-1}$. These sample sizes balance computational cost and predictive performance, since the performance gains diminish beyond approximately 15000 in-context samples. The sensitivity to in-context sample size is examined in Section~\ref{sec:S2} of the Supplementary Material.

\subsection{Computational cost}

All experiments are conducted on a single NVIDIA RTX 6000 GPU. TabPFN-NYSM, TabPFN-HRRR, and TabPFN-Hybrid use 420, 331, and 745 (= 420 + 325) predictor variables, respectively, corresponding to NYSM observations, HRRR model guidance, and their combination. 

For each forecast lead time, in-context learning and prediction for all 5000 test samples require approximately 120~s of wall-clock time. Thus, the complete 6-h forecast, consisting of 72 five-minute forecast steps for all 5,000 test samples, requires approximately 140~min on the RTX 6000.

\subsection{Model evaluation metrics}

Model performance was evaluated using pointwise and distributional error metrics. Pointwise accuracy was quantified by the root-mean-square error (RMSE) between predicted and NYSM-observed gust magnitudes across all 122 stations and evaluation samples at each forecast lead time. The spatial distribution of gusts was assessed using the first-order Kantorovich distance \citep{kantorovitchTranslocationMasses1958,peyre2020computationaloptimaltransport} between normalized forecast and observed wind-gust fields. With both fields normalized to unit total mass, the Kantorovich distance (km) measures the minimum transportation cost required to transform the predicted distribution into the observed distribution without accounting for the error in gust magnitude. Therefore, we also compute the logarithmic bias ratio to account for magnitude errors:

\begin{equation}
\mathrm{Bias}_{\log}
=
\log{\frac{\sum_i{G_{\mathrm{pred},i}+\epsilon}}{\sum_i{G_{\mathrm{obs},i}+\epsilon}}},
\end{equation}
where \(G_{\mathrm{pred},i}\) and \(G_{\mathrm{obs},i}\) denote the predicted and observed gust magnitudes at station \(i\), respectively, and \(\epsilon=0.0001\) prevents division by zero. This metric is symmetric: a factor-of-two overprediction and a factor-of-two underprediction yield log bias ratios of equal magnitude but opposite sign. Positive (negative) values indicate overprediction (underprediction). A synthetic example illustrating the behavior of RMSE, Kantorovich distance, and log bias ratio is provided in Section~\ref{sec:S3} of the Supplementary Material.

\section{Results}
\label{sec:results}

\subsection{Overall performance}

\begin{figure}
 \centering
        \includegraphics[width=0.9\textwidth]{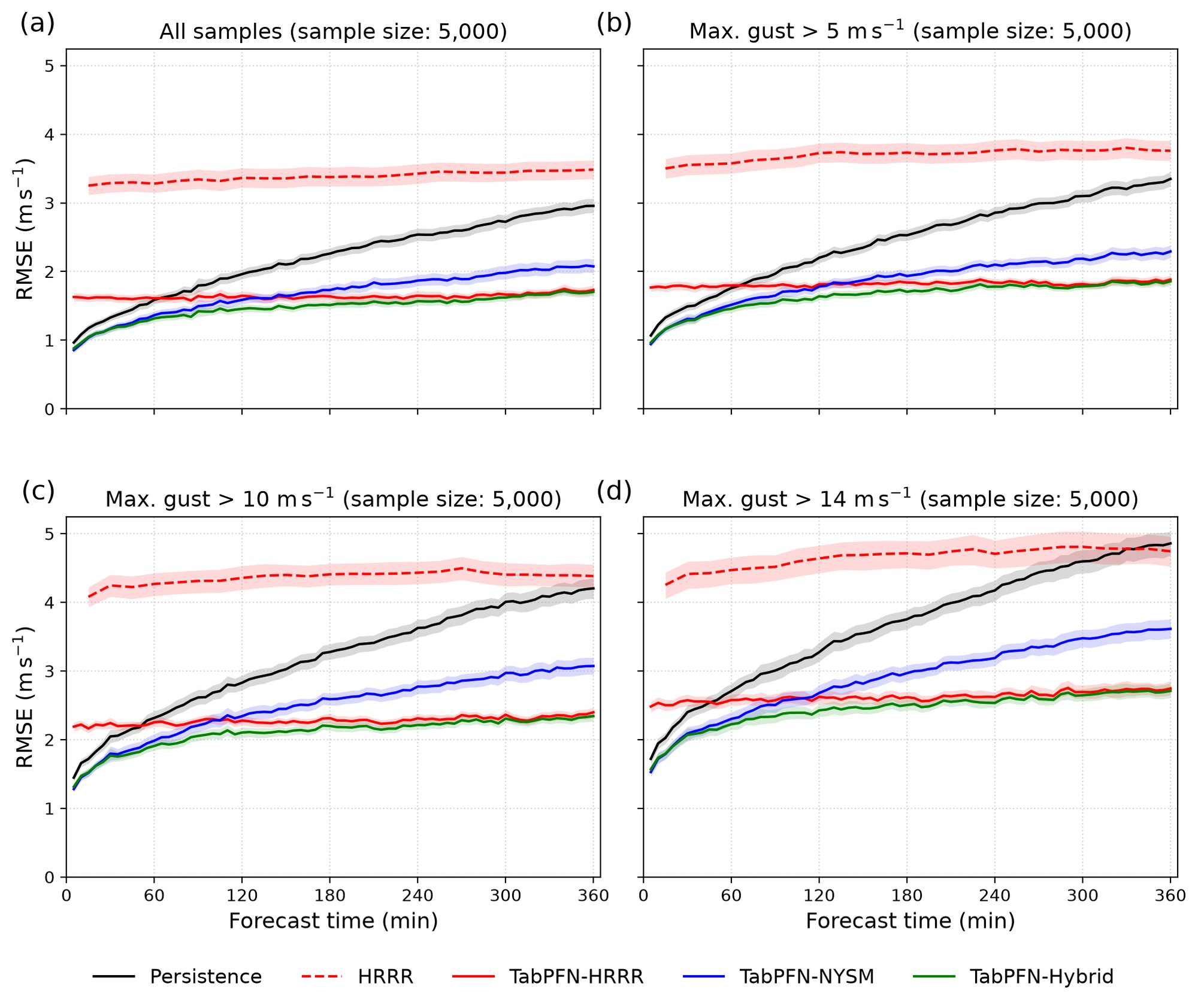}
 \caption{RMSE of the different approaches as a function of lead time for 6-h wind-gust prediction across all 122 stations in 2023. Panel (a) uses 5,000 randomly selected samples; panels (b)–(d) use separate sets of 5,000 samples with maximum observed 6-h gusts exceeding 5, 10, and 14~m~s$^{-1}$, respectively. In (b)–(d), samples from the same station are initialized at least 12 h apart. Black, dashed red, solid red, blue, and green lines represent Persistence, HRRR, TabPFN-HRRR, TabPFN-NYSM, and TabPFN-Hybrid, respectively. Shading indicates 95\% confidence intervals from 2,000 bootstrap resamples of whole forecast-issue days, preserving the grouping of samples from the same weather event.}
\label{fig1}
\end{figure}

The proposed hybrid wind-gust nowcasting framework (TabPFN-Hybrid) is evaluated against four baselines (Persistence, HRRR, TabPFN-NYSM, and TabPFN-HRRR) for 6-h prediction of 10-m wind gusts at the NYSM stations in 2023. Figure~\ref{fig1}a shows the RMSE as a function of forecast lead time.

The raw HRRR 10-m gust potential exhibits consistently large errors, with RMSE values between approximately 3.25 and 3.50 m~s$^{-1}$, which primarily stem from a substantial positive bias in the HRRR gust potential, consistent with the findings of \citet{Fovell_Gallagher_2022}. Statistical postprocessing with TabPFN-HRRR reduces the RMSE by nearly 50\%, to approximately 1.6–1.7 m~s$^{-1}$, with little degradation over the 6-h forecast period. This remarkably stable skill suggests that the HRRR forecast fields contain useful forward-looking information for wind-gust nowcasting.

In contrast, Persistence performs well at short lead times, with RMSE increasing from approximately 1.0 to 1.6 m~s$^{-1}$ during the first hour. Beyond that, its error grows rapidly: it exceeds the TabPFN-HRRR error at approximately 1 h and approaches 3.0 m~s$^{-1}$ by 6 h. Using only the NYSM observations, TabPFN-NYSM yields an RMSE of approximately 2 m~s$^{-1}$ at 6-h lead time, which is roughly 30\% lower than that of Persistence. Despite this substantial improvement, the TabPFN-NYSM error increases with lead time and exceeds that of TabPFN-HRRR after approximately 130~min.

The proposed TabPFN-Hybrid framework achieves the lowest RMSE throughout the 6-h forecast window. Its errors remain close to those of TabPFN-NYSM at short lead times and asymptotically approach those of TabPFN-HRRR at longer lead times. These results demonstrate that combining recent surface observations with forward-looking NWP guidance provides both short-term local accuracy and longer-range forecast stability.

When the evaluation is restricted to forecast windows with maximum observed gusts exceeding 5, 10, and 14 m~s$^{-1}$ (Figs.~\ref{fig1}b--d), the RMSE generally increases with the threshold but the relative performance of the different approaches remains consistent. Thus, TabPFN-Hybrid performs well for weak, moderate, and strong gust scenarios.

\subsection{Spatial verification across the mesonet}
\label{sec:spatialverif}

\begin{figure}
 \centering
        \includegraphics[width=\textwidth]{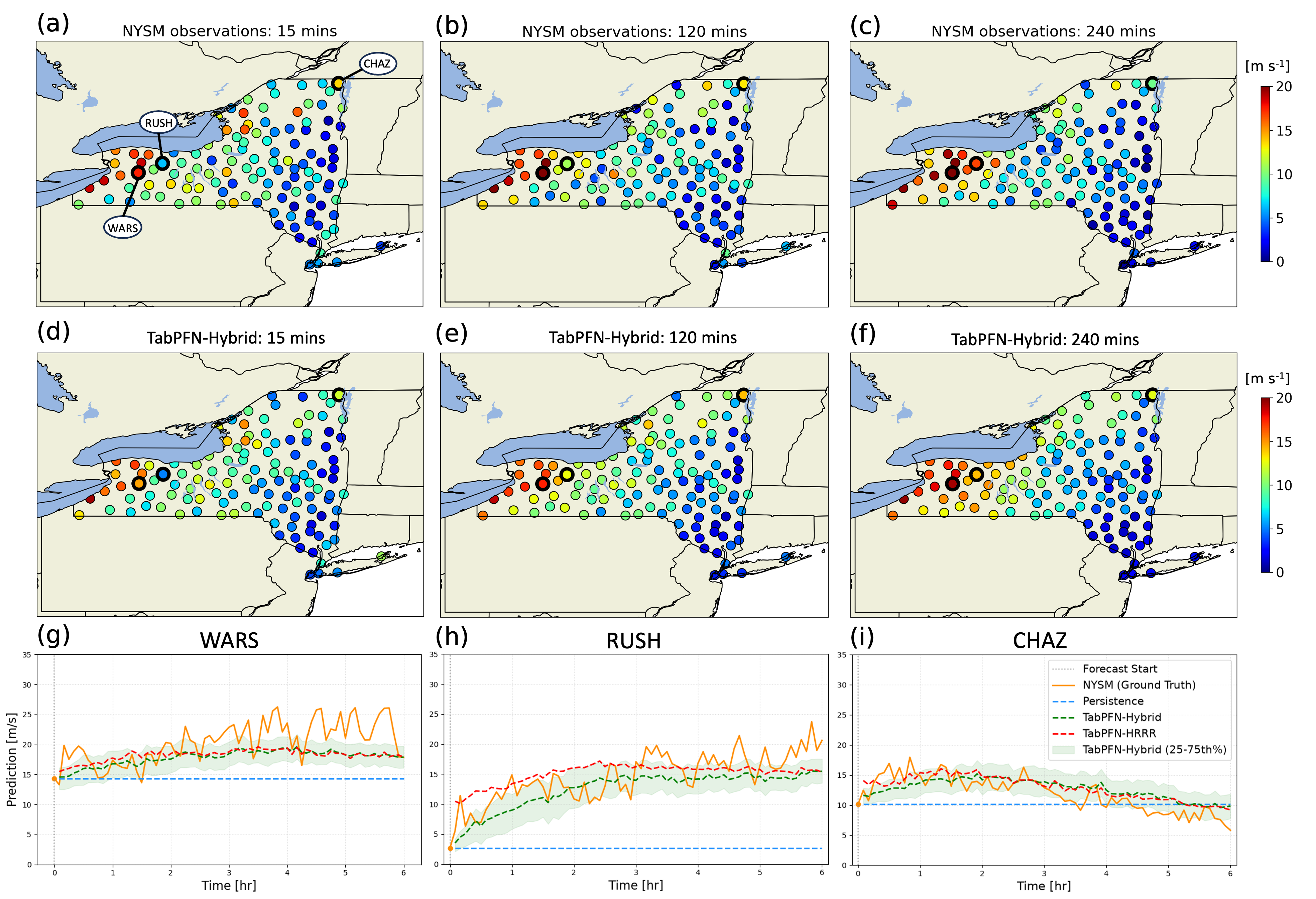}
 \caption{Observed and predicted 10-m wind gusts (m~s$^{-1}$) during the 26 March 2023 event, initialized at 00~UTC. The top (a--c) and middle (d--f) rows show NYSM observations and TabPFN-Hybrid predictions, respectively, across 122 stations at lead times of 15, 120, and 240 min (left to right). The bottom row (g--i) shows 6-h time series of observed and predicted gusts at three representative stations (WARS, RUSH, and CHAZ), marked in (a). Green shading denotes the 25th--75th percentile range of TabPFN-Hybrid predictions.}
\label{fig2}
\end{figure}

To evaluate the proposed hybrid approach during a high-impact weather event, Figs.~\ref{fig2}a--f compare the TabPFN-Hybrid gust predictions with NYSM observations during the extreme wind gust event of 26 March 2023. At 15-min lead time, the model reproduces the observed spatial pattern, including gusts exceeding approximately 15~m~s$^{-1}$ over western New York and the pronounced west-to-east wind gust gradient (Figs.~\ref{fig2}a,d). At 120- and 240-min lead times, the model also captures the expansion and intensification of the high-gust region, with more stations exceeding 12~m~s$^{-1}$, consistent with the observed evolution (Figs.~\ref{fig2}b,c,e,f).

At individual stations, TabPFN-Hybrid captures the strengthening gusts at WARS and RUSH (Figs.~\ref{fig2}g,h). At RUSH, the observations generally fall within the predicted 25th--75th percentile range. At WARS, however, the observed peaks after approximately 2.5~h exceed this range; in other words, the most intense gusts are underestimated. In contrast to TabPFN-Hybrid, TabPFN-HRRR overestimates the gusts at RUSH during the first 3~h, with an initial error of approximately 7.5~m~s$^{-1}$, whereas Persistence substantially underestimates the strengthening gusts at both stations. CHAZ provides a post-frontal case, with gusts weakening from approximately 17 to 6~m~s$^{-1}$ (Fig.~\ref{fig2}i). TabPFN-Hybrid captures this decreasing trend, which indicates that it can represent both strengthening and weakening gust regimes.

\begin{figure}
 \centering
        \includegraphics[width=0.9\textwidth]{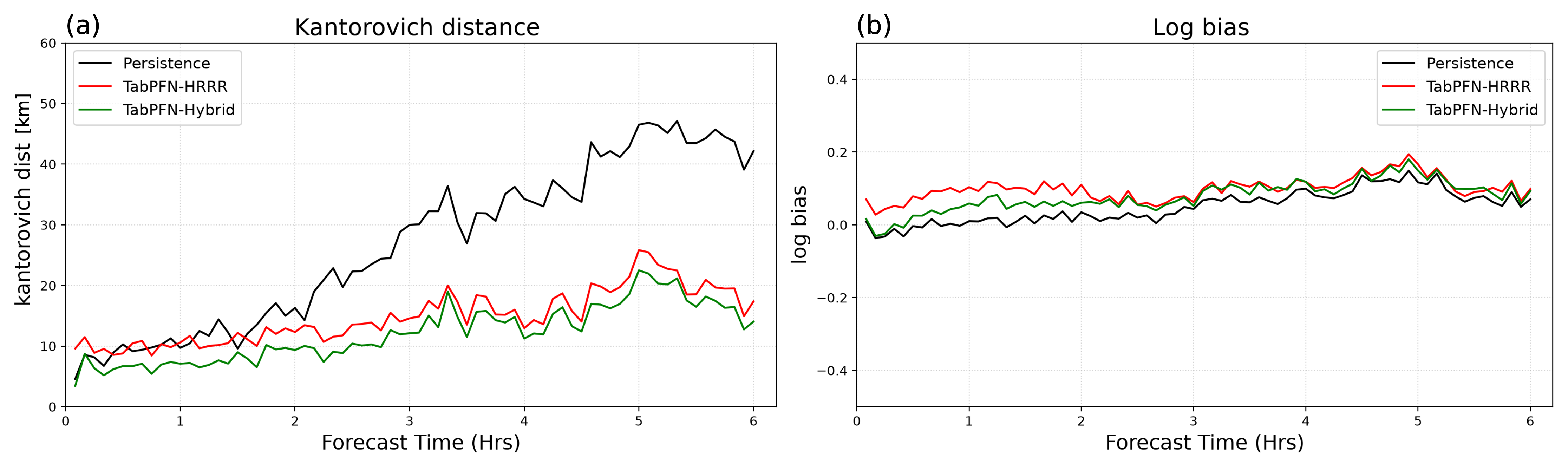}
 \caption{Time series of (a) the Kantorovich distance and (b) the log bias ratio between the predicted and observed 10-m wind-gust fields over the 122 NYSM stations for the 26 March 2023 event (initialized at 00~UTC). }
\label{fig3}
\end{figure}

Figure~\ref{fig3} evaluates the predicted spatial gust distribution during the 26 March 2023 event using the Kantorovich distance and log bias ratio across all 122 stations. The Kantorovich distance of Persistence increases rapidly, from approximately 5~km shortly after initialization to more than 40~km after approximately 4.5~h. In contrast, TabPFN-HRRR and TabPFN-Hybrid maintain substantially lower Kantorovich distances, which mostly remain below 20~km and peak at approximately 25~km near 5~h (Fig.~\ref{fig3}a). 

All three approaches have relatively small log bias ratios throughout the 6-h forecast period (Fig.~\ref{fig3}b). Furthermore, TabPFN-Hybrid generally achieves slightly lower Kantorovich distances and log bias ratios than TabPFN-HRRR. Section~\ref{sec:S4} of the Supplementary Material presents two additional extreme gust events, on 3 February and 1 April 2023. In both cases, the hybrid approach shows similar improvements over the other baselines, which supports its robustness.

\section{Feature attribution dynamics}
\label{sec:feature-attribution}

\begin{figure}
 \centering
        \includegraphics[width=\textwidth]{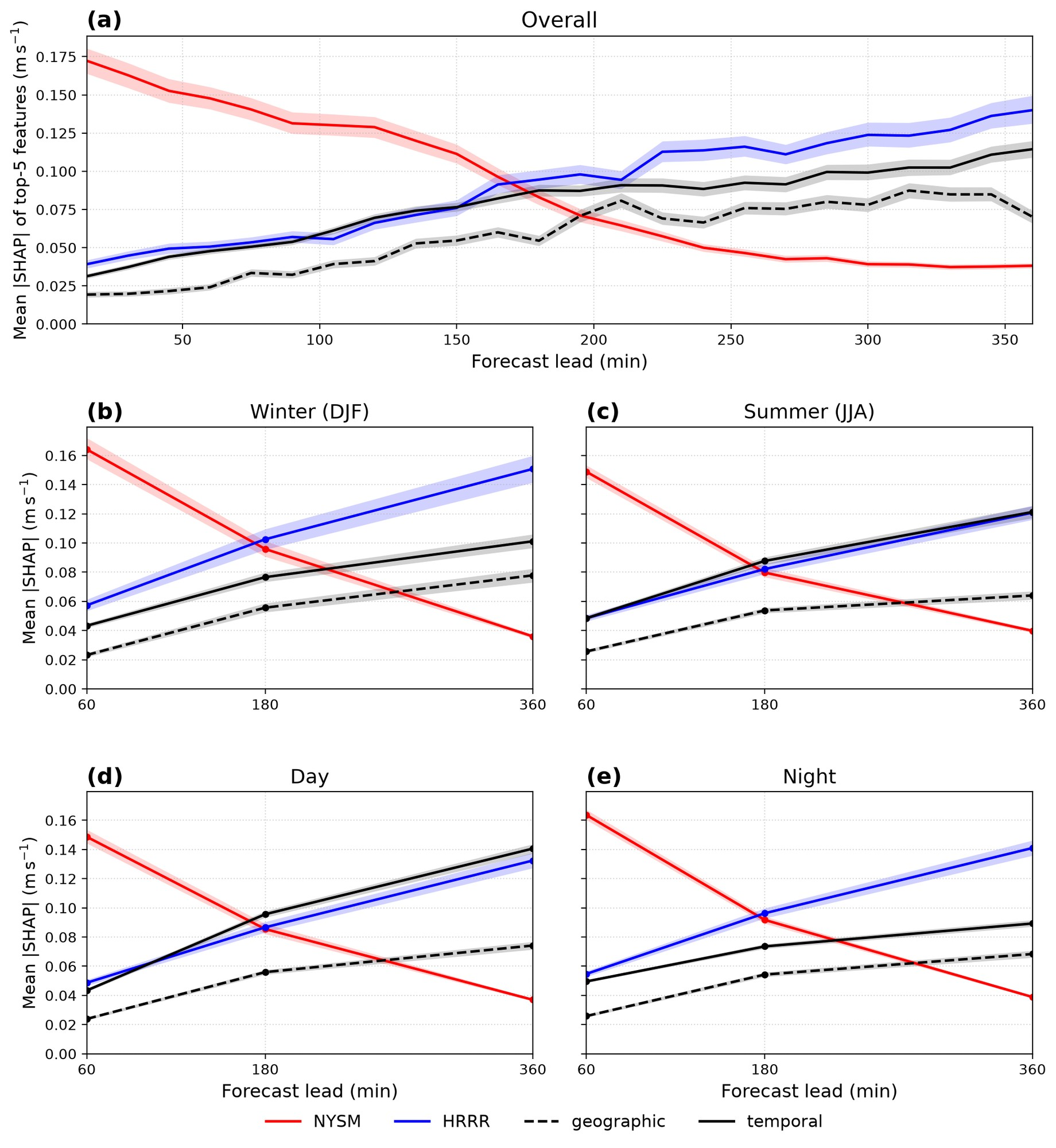}
 \caption{(a) Mean absolute SHAP values of the four predictor types versus lead time for a stratified subset of 480 test samples from 2023, with shading indicating 95\% confidence intervals from 2,000 bootstrap resamples. (b)--(e) Mean absolute SHAP values at lead times of 60, 180, and 360~min for the 5,000 test samples during (b) winter (DJF), (c) summer (JJA), (d) daytime, and (e) nighttime.  Daytime and nighttime are defined by solar elevation at the target station at initialization of $\geq 0^\circ$ and $< 0^\circ$, respectively. Shading in (b)--(e) shows 95\% intervals from 2,000 bootstrap resamples of calendar days. Red, blue, solid black, and dashed black lines represent NYSM, HRRR, temporal, and geographic predictors, respectively.}
\label{fig4}
\end{figure}

Feature importance was assessed using SHAP (SHapley Additive exPlanations; \citealp{lundbergUnifiedApproachInterpreting2017}) values, which are natively supported in TabPFN v3, to interpret the learned sources of predictability. Predictors were grouped into four categories: NYSM observations, HRRR forecast guidance, temporal encoding, and geographic encoding. To avoid dominance by a single highly ranked feature, the importance of each category is calculated as the mean absolute SHAP value of the top five features. Categories with fewer than five features (e.g., temporal and location encoding) uses the mean absolute SHAP value of all available features.

The temporal evolution of feature importance reveals a clear transition in the dominant source of forecast skill (Fig.~\ref{fig4}a). During the first hour, predictions are primarily controlled by NYSM observations from the preceding 6 h, which reflects the strong autocorrelation of near-surface gusts at short time scales. As lead time increases, the importance of observational history decreases, while the contribution of HRRR predictors increases. By approximately 3 h, HRRR feature importance becomes comparable to that of NYSM observations, which is consistent with the crossover of the TabPFN-HRRR and TabPFN-NYSM RMSE curves between 2 and 3 h in Fig.~\ref{fig1}a. By 6 h, predictions are dominated by HRRR guidance. This transition explains why observation-based methods perform best at short lead times while HRRR-based approaches retain greater skill at longer lead times (Fig.~\ref{fig1}).

Similar trends are found when the SHAP analysis is applied to samples from different seasons (Figs.~\ref{fig4}b,c) and to daytime versus nighttime samples (Figs.~\ref{fig4}d,e). In all cases, NYSM observations dominate at short lead times, whereas HRRR guidance dominates at 6-h lead time. Interestingly, the temporal encoding becomes as important as the HRRR information at 6-h lead time during summer (Fig.~\ref{fig4}c) and daytime (Fig.~\ref{fig4}d). One plausible reason is because boundary-layer turbulent mixing evolves systematically with solar radiation, making temporal information more useful during summer and daytime.

\section{Downstream applications}
\label{sec:downstream_applications}

\begin{figure}
 \centering
        \includegraphics[width=\textwidth]{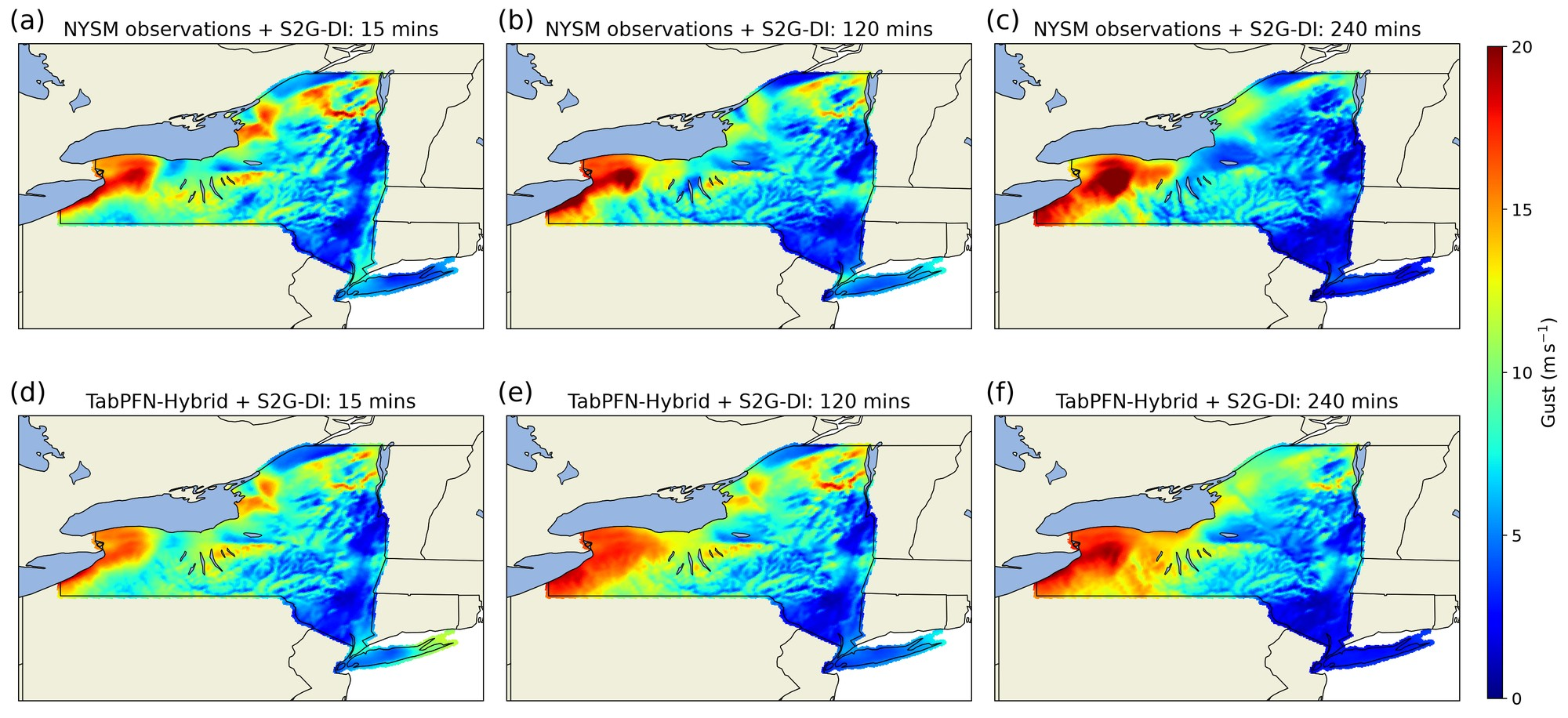}
 \caption{S2G-DI downscaled 10-m wind-gust fields for the 26 March 2023 event, obtained from (a--c) NYSM observations and (d--f) TabPFN-Hybrid predictions. From left to right, the columns correspond to lead times of 15, 120, and 240~min.}
\label{fig5}
\end{figure}

One downstream application of the TabPFN-Hybrid framework is to couple its station-based predictions with the Sparse-to-Gridded Deep Interpolation (S2G-DI; \citealp{S2GDI}) model. S2G-DI is a deep learning framework for spatial interpolation of station observations, and it generates spatially continuous wind-gust fields. Figure~\ref{fig5} compares the S2G-DI fields obtained from the NYSM observations (Figs.~\ref{fig5}a--c) and the TabPFN-Hybrid predictions (Figs.~\ref{fig5}d--f) for the 26 March 2023 event at 15, 120, and 240~min lead times. The spatially-interpolated predictions slightly underestimate the peak gust magnitude. Nonetheless, they capture the strengthening of the extreme wind gusts over western New York State and provide finer-scale spatial detail beyond the discrete station locations. This example illustrates how the proposed framework can be coupled with spatial interpolation models to extend station-based nowcasts into spatially continuous products for the nowcasting and monitoring of extreme wind-gust events.

\section{Conclusions}
\label{sec:conclusions}

In this study, we have developed and evaluated a 6-h wind-gust nowcasting framework based on a pretrained tabular foundation model (TabPFN). The framework integrates recent surface observations from the New York State Mesonet (NYSM) with forward-looking guidance from the High-Resolution Rapid Refresh (HRRR) model. By formulating gust nowcasting as a heterogeneous tabular regression problem, the framework unifies observation-based nowcasting and statistical postprocessing of numerical weather prediction (NWP) within a single pretrained model.

The results demonstrate that surface observations and NWP guidance provide complementary sources of predictability: observation-based models perform best at short lead times, whereas statistically postprocessed NWP guidance is more skillful and stable at longer lead times. By integrating both sources, the proposed hybrid framework (TabPFN-Hybrid) achieves the lowest root-mean-square error (RMSE) across the 6-h forecast horizon among all the approaches considered. For the extreme gust event of 26 March 2023, the hybrid framework captures the expansion and eastward migration of the extreme-gust region over western New York. It also best reproduces the observed spatial gust distribution, as measured by the Kantorovich distance.

SHAP analysis reveals a gradual transition in predictor importance: recent NYSM observations dominate short-lead forecasts, while HRRR-derived predictors become increasingly important and eventually dominate at longer lead times. This provides a physically interpretable explanation for the changes in relative forecast skill across model configurations and the hybrid model's superior performance.

We have also demonstrated a downstream application of the proposed framework by coupling it with the S2G-DI model \citep{S2GDI}, a deep learning framework for generating high-resolution wind gust fields from sparse observations. The interpolated predictions capture the strengthening of gusts over western New York and provide finer-scale spatial detail beyond the discrete station observations. This integration offers a potential pathway toward spatially continuous nowcasting and monitoring of extreme wind-gust events.

The results presented in this study assume that HRRR forecasts from the current cycle are available at prediction time, which may not hold operationally because of data-delivery delays. Section~\ref{sec:S5} of the Supplementary Material shows that performance is nearly identical when HRRR forecasts initialized several hours earlier are used, supporting operational practicality.

Although demonstrated for wind-gust nowcasting over New York State, the framework can be extended to other meteorological prediction tasks involving heterogeneous tabular data. Future work will also explore applicability of the proposed framework to other observational network and the inclusion of additional predictors, including radar, satellite, convective available potential energy (CAPE), and vertical wind shear. Further extensions will consider probabilistic forecasting and applications to other severe-weather hazards.

\section*{Acknowledgments}
We thank the New York State Mesonet (NYSM) for providing the observational data used in this research. Original funding for the NYSM buildup was provided by Federal Emergency Management Agency grant FEMA-4085-DR-NY. The continued operation and maintenance of the NYSM is supported by the National Mesonet Program, University at Albany, Federal and private grants, and others.

\section*{Funding}
This research was supported by the Weather Innovation and Smart Energy and Resilience (WISER) center, funded by the U.S. National Science Foundation Industry--University Cooperative Research Centers (IUCRC) program.

\section*{Author contributions}
Chau-Lam Yu is responsible for experiment design, methodology, code development, running experiments, and manuscript writing. Harish Baki is responsible for code development and manuscript writing. Sukanta Basu contributed to methodology and to review and editing of the manuscript. All authors read and approved the final manuscript.

\section*{Data availability statement}
The HRRR dataset is publicly available from the Google Cloud Storage archive at \url{https://storage.googleapis.com/high-resolution-rapid-refresh/}. The NYSM observations are hosted at \url{https://nysmesonet.org} and can be requested through their data request page at \url{https://nysmesonet.org/weather/requestdata}. The Python code for the TabPFN experiments is available at \url{https://github.com/HarishBaki/TabPFN-based-gust-nowcasting-from-mesonet-observations}.

\bibliographystyle{plainnat}
\bibliography{references}

\begin{thebibliography}{43}
\providecommand{\natexlab}[1]{#1}
\providecommand{\url}[1]{\texttt{#1}}
\expandafter\ifx\csname urlstyle\endcsname\relax
  \providecommand{\doi}[1]{doi: #1}\else
  \providecommand{\doi}{doi: \begingroup \urlstyle{rm}\Url}\fi

\bibitem[Ba{\"\i}le and Muzy(2023)]{BAILE2023125644}
Rachel Ba{\"\i}le and Jean-Fran{\c{c}}ois Muzy.
\newblock Leveraging data from nearby stations to improve short-term wind speed
  forecasts.
\newblock \emph{Energy}, 263:\penalty0 125644, 2023.
\newblock \doi{10.1016/j.energy.2022.125644}.

\bibitem[Baki et~al.(2026)Baki, Pierzyna, and Basu]{S2GDI}
Harish Baki, Maximilian Pierzyna, and Sukanta Basu.
\newblock {S2G} deep interpolation: A deep learning framework for generating
  high-resolution wind gust fields from sparse mesonet observations.
\newblock \emph{Artificial Intelligence for the Earth Systems}, 5\penalty0
  (4):\penalty0 e250111, 2026.
\newblock \doi{10.1175/AIES-D-25-0111.1}.

\bibitem[Benjamin et~al.(2020)Benjamin, James, Brown, Szoke, Kenyon, and
  Ahmadov]{Benjamin_etal_2020}
S.~G. Benjamin, E.~P. James, J.~M. Brown, E.~J. Szoke, J.~S. Kenyon, and
  R.~Ahmadov.
\newblock Diagnostic fields developed for hourly updated {NOAA} weather models.
\newblock NOAA Technical Memorandum OAR GSD-66, NOAA, 2020.
\newblock URL \url{https://doi.org/10.25923/98fy-xx71}.

\bibitem[Bremnes(2020)]{Bremnes_2020}
John~Bj{\o}rnar Bremnes.
\newblock Ensemble postprocessing using quantile function regression based on
  neural networks and {Bernstein} polynomials.
\newblock \emph{Monthly Weather Review}, 148\penalty0 (1):\penalty0 403--414,
  2020.
\newblock \doi{10.1175/MWR-D-19-0227.1}.

\bibitem[Brotzge et~al.(2020)Brotzge, Wang, Thorncroft, Joseph, Bain, Bassill,
  Farruggio, Freedman, Hemker, Johnston, Kane, McKim, Miller, Minder, Naple,
  Perez, Schwab, Schwab, and Sicker]{NewYorkStateMesonet}
Jerald~A. Brotzge, J.~Wang, C.~D. Thorncroft, E.~Joseph, N.~Bain, N.~Bassill,
  N.~Farruggio, J.~M. Freedman, K.~Hemker, D.~Johnston, E.~Kane, S.~McKim,
  S.~D. Miller, J.~R. Minder, P.~Naple, S.~Perez, James~J. Schwab, M.~J.
  Schwab, and J.~Sicker.
\newblock A technical overview of the new york state mesonet standard network.
\newblock \emph{Journal of Atmospheric and Oceanic Technology}, 37\penalty0
  (10):\penalty0 1827 -- 1845, 2020.
\newblock \doi{10.1175/JTECH-D-19-0220.1}.
\newblock URL
  \url{https://journals.ametsoc.org/view/journals/atot/37/10/jtech-d-19-0220.1.xml}.

\bibitem[Coburn and Pryor(2022)]{CoburnPryor2022}
Jacob Coburn and Sara~C. Pryor.
\newblock Do machine learning approaches offer skill improvement for short-term
  forecasting of wind gust occurrence and magnitude?
\newblock \emph{Weather and Forecasting}, 37\penalty0 (5):\penalty0 525--543,
  2022.
\newblock \doi{10.1175/WAF-D-21-0118.1}.

\bibitem[Coburn et~al.(2022)Coburn, Arnheim, and
  Pryor]{CoburnJacobArnheimJulianPryor2022}
Jacob Coburn, Julian Arnheim, and Sara~C. Pryor.
\newblock Short-term forecasting of wind gusts at airports across {CONUS} using
  machine learning.
\newblock \emph{Earth and Space Science}, 9\penalty0 (12):\penalty0
  e2022EA002486, 2022.
\newblock \doi{10.1029/2022EA002486}.

\bibitem[Collins et~al.(2024)Collins, Lebo, Cox, Hammer, Brothers, Geerts,
  Capella, and McCorkle]{collinsForecastingHighWind2024}
E.~Collins, Z.~J. Lebo, R.~Cox, C.~Hammer, M.~Brothers, B.~Geerts, R.~Capella,
  and S.~McCorkle.
\newblock Forecasting high wind events in the {HRRR} model over {Wyoming} and
  {Colorado}. {Part I}: Evaluation of wind speeds and gusts.
\newblock \emph{Weather and Forecasting}, 39\penalty0 (5):\penalty0 705--723,
  2024.
\newblock \doi{10.1175/WAF-D-23-0036.1}.

\bibitem[{ECMWF}(2023)]{ECMWF2023}
{ECMWF}.
\newblock {IFS} documentation {CY48R1} -- {Part IV}: Physical processes.
\newblock Technical report, European Centre for Medium-Range Weather Forecasts,
  Reading, UK, 2023.
\newblock URL \url{https://doi.org/10.21957/02054f0fbf}.

\bibitem[Erickson et~al.(2025)Erickson, Purucker, Tschalzev, Holzm{\"u}ller,
  Desai, Salinas, and Hutter]{NEURIPS2025_1697e3fb}
Nick Erickson, Lennart Purucker, Andrej Tschalzev, David Holzm{\"u}ller,
  Prateek Desai, David Salinas, and Frank Hutter.
\newblock {TabArena}: A living benchmark for machine learning on tabular data.
\newblock In \emph{Advances in Neural Information Processing Systems},
  volume~38, pages 17285--17350, 2025.
\newblock \doi{10.52202/085713-0519}.

\bibitem[Fovell and Gallagher(2022)]{Fovell_Gallagher_2022}
Robert~G. Fovell and Alex Gallagher.
\newblock An evaluation of surface wind and gust forecasts from the
  {High-Resolution Rapid Refresh} model.
\newblock \emph{Weather and Forecasting}, 37\penalty0 (6):\penalty0 1049--1068,
  2022.
\newblock \doi{10.1175/WAF-D-21-0176.1}.

\bibitem[Gneiting et~al.(2005)Gneiting, Raftery, Westveld, and
  Goldman]{Gneiting_etal_2005}
Tilmann Gneiting, Adrian~E. Raftery, Anton~H. Westveld, and Tom Goldman.
\newblock Calibrated probabilistic forecasting using ensemble model output
  statistics and minimum {CRPS} estimation.
\newblock \emph{Monthly Weather Review}, 133\penalty0 (5):\penalty0 1098--1118,
  2005.
\newblock \doi{10.1175/MWR2904.1}.

\bibitem[Grinsztajn et~al.(2026)Grinsztajn, Flöge, Key, Birkel, Jund, Roof,
  Manium, Hoo, Bühler, Garg, Safaric, Robertson, Jäger, Alessi, Hayler,
  Moroshan, Purucker, Singer, Arazi, Siems, Metzen, Grab, Erickson, Guo,
  Kalfon, Bing, Salinas, Cornu, Wehrhahn, Kriuchkova, Kaya, Sidhoum, Salmon,
  Chen, Hulsebos, LeCun, Müller, Schölkopf, Gambhir, Hollmann, and
  Hutter]{grinsztajn2026tabpfn3technicalreport}
Léo Grinsztajn, Klemens Flöge, Oscar Key, Felix Birkel, Philipp Jund, Brendan
  Roof, Mihir Manium, Shi~Bin Hoo, Magnus Bühler, Anurag Garg, Dominik
  Safaric, Jake Robertson, Benjamin Jäger, Simone Alessi, Adrian Hayler,
  Vladyslav Moroshan, Lennart Purucker, Philipp Singer, Alan Arazi, Julien
  Siems, Jan~Hendrik Metzen, Georg Grab, Nick Erickson, Siyuan Guo, Eliott
  Kalfon, Simon Bing, David Salinas, Clara Cornu, Lilly~Charlotte Wehrhahn,
  Diana Kriuchkova, Kursat Kaya, Lydia Sidhoum, Marie Salmon, Jerry Chen,
  Madelon Hulsebos, Yann LeCun, Samuel Müller, Bernhard Schölkopf, Sauraj
  Gambhir, Noah Hollmann, and Frank Hutter.
\newblock Tabpfn-3: Technical report, 2026.
\newblock URL \url{https://arxiv.org/abs/2605.13986}.

\bibitem[Hieta and Partio(2025)]{HietaLeilaPartio2025}
Leila Hieta and Mikko Partio.
\newblock Operational machine learning post-processing of short-range
  temperature, humidity, wind speed and gust forecasts.
\newblock \emph{Meteorological Applications}, 32\penalty0 (4):\penalty0 e70074,
  2025.
\newblock \doi{10.1002/met.70074}.

\bibitem[Hollmann et~al.(2023)Hollmann, M{\"u}ller, Eggensperger, and
  Hutter]{hollmannTabPFNTransformerThat2023}
N.~Hollmann, S.~M{\"u}ller, K.~Eggensperger, and F.~Hutter.
\newblock {TabPFN}: A transformer that solves small tabular classification
  problems in a second.
\newblock In \emph{International Conference on Learning Representations
  ({ICLR})}, 2023.
\newblock URL \url{https://openreview.net/forum?id=cp5PvcI6w8_}.

\bibitem[Jahan et~al.(2024)Jahan, Cerrai, and Astitha]{JahanCerraiAstitha_2024}
Israt Jahan, Diego Cerrai, and Marina Astitha.
\newblock Storm gust prediction with the integration of machine learning
  algorithms and {WRF} model variables for the {Northeast United States}.
\newblock \emph{Artificial Intelligence for the Earth Systems}, 3\penalty0
  (3):\penalty0 e230047, 2024.
\newblock \doi{10.1175/AIES-D-23-0047.1}.

\bibitem[Kahl(2020)]{ForecastingPeakWindGust}
Jonathan D.~W. Kahl.
\newblock Forecasting peak wind gusts using meteorologically stratified gust
  factors and {MOS} guidance.
\newblock \emph{Weather and Forecasting}, 35\penalty0 (3):\penalty0 1129--1143,
  2020.
\newblock \doi{10.1175/WAF-D-20-0045.1}.

\bibitem[Kantorovitch(1958)]{kantorovitchTranslocationMasses1958}
L.~Kantorovitch.
\newblock On the translocation of masses.
\newblock \emph{Management Science}, 5\penalty0 (1):\penalty0 1--4, 1958.
\newblock \doi{10.1287/mnsc.5.1.1}.

\bibitem[Kartal et~al.(2023)Kartal, Basu, and Watson]{wes-8-1533-2023}
S.~Kartal, S.~Basu, and S.~J. Watson.
\newblock A decision-tree-based measure--correlate--predict approach for peak
  wind gust estimation from a global reanalysis dataset.
\newblock \emph{Wind Energy Science}, 8\penalty0 (10):\penalty0 1533--1551,
  2023.
\newblock \doi{10.5194/wes-8-1533-2023}.

\bibitem[Kolendowicz et~al.(2016)Kolendowicz, Taszarek, and
  Czernecki]{kolendowiczConvectiveNonconvectiveWind2016}
L.~Kolendowicz, M.~Taszarek, and B.~Czernecki.
\newblock Convective and non-convective wind gusts in {Poland}, 2001--2015.
\newblock \emph{Meteorology Hydrology and Water Management}, 4\penalty0
  (2):\penalty0 15--21, 2016.
\newblock \doi{10.26491/mhwm/63636}.

\bibitem[Kretzschmar et~al.(2004)Kretzschmar, Eckert, Cattani, and
  Eggimann]{NeuralNetworkClassifiersforLocalWindPrediction}
Ralf Kretzschmar, Pierre Eckert, Daniel Cattani, and Fritz Eggimann.
\newblock Neural network classifiers for local wind prediction.
\newblock \emph{Journal of Applied Meteorology}, 43\penalty0 (5):\penalty0
  727--738, 2004.
\newblock \doi{10.1175/2057.1}.

\bibitem[Li et~al.(2026)Li, Yang, Chen, Han, Song, Han, Liu, Chen, and
  Wu]{liNewApproachNowcasting2026a}
Xinze Li, Lu~Yang, Mingxuan Chen, Lei Han, Linye Song, Feng Han, Ruiting Liu,
  Shangfeng Chen, and Jingya Wu.
\newblock A new approach to nowcasting thunderstorm gusts based on a
  spatiotemporal decoupling architecture and multi-scale feature learning.
\newblock \emph{Journal of Geophysical Research: Machine Learning and
  Computation}, 3\penalty0 (2):\penalty0 e2025JH000896, 2026.
\newblock \doi{10.1029/2025JH000896}.

\bibitem[Liu et~al.(2024)Liu, Yang, Chen, Song, Han, and
  Xu]{liuDeepLearningApproach2024a}
Y.~Liu, L.~Yang, M.~Chen, L.~Song, L.~Han, and J.~Xu.
\newblock A deep learning approach for forecasting thunderstorm gusts in the
  {Beijing--Tianjin--Hebei} region.
\newblock \emph{Advances in Atmospheric Sciences}, 41\penalty0 (7):\penalty0
  1342--1363, 2024.
\newblock \doi{10.1007/s00376-023-3255-7}.

\bibitem[Lundberg and Lee(2017)]{lundbergUnifiedApproachInterpreting2017}
S.~M. Lundberg and S.-I. Lee.
\newblock A unified approach to interpreting model predictions.
\newblock In \emph{Advances in Neural Information Processing Systems},
  volume~30, pages 4765--4774, 2017.

\bibitem[Mercer et~al.(2008)Mercer, Richman, Bluestein, and
  Brown]{StatisticalModelingofDownslopeWindstormsinBoulderColorado}
Andrew~E. Mercer, Michael~B. Richman, Howard~B. Bluestein, and John~M. Brown.
\newblock Statistical modeling of downslope windstorms in {Boulder, Colorado}.
\newblock \emph{Weather and Forecasting}, 23\penalty0 (6):\penalty0 1176--1194,
  2008.
\newblock \doi{10.1175/2008WAF2007067.1}.

\bibitem[Messner et~al.(2017)Messner, Mayr, and Zeileis]{Messner_etal_2017}
Jakob~W. Messner, Georg~J. Mayr, and Achim Zeileis.
\newblock Nonhomogeneous boosting for predictor selection in ensemble
  postprocessing.
\newblock \emph{Monthly Weather Review}, 145\penalty0 (1):\penalty0 137--147,
  2017.
\newblock \doi{10.1175/MWR-D-16-0088.1}.

\bibitem[Mohr et~al.(2017)Mohr, Kunz, Richter, and
  Ruck]{mohrStatisticalCharacteristicsConvective2017}
S.~Mohr, M.~Kunz, A.~Richter, and B.~Ruck.
\newblock Statistical characteristics of convective wind gusts in {Germany}.
\newblock \emph{Natural Hazards and Earth System Sciences}, 17\penalty0
  (6):\penalty0 957--969, 2017.
\newblock \doi{10.5194/nhess-17-957-2017}.

\bibitem[M{\"u}ller et~al.(2022)M{\"u}ller, Hollmann, Arango, Grabocka, and
  Hutter]{mullerTransformersCanBayesian2022}
S.~M{\"u}ller, N.~Hollmann, S.~Arango, J.~Grabocka, and F.~Hutter.
\newblock Transformers can do {Bayesian} inference.
\newblock In \emph{International Conference on Learning Representations
  ({ICLR})}, 2022.
\newblock URL \url{https://openreview.net/forum?id=KSugKcbNf9}.

\bibitem[Pantillon et~al.(2018)Pantillon, Lerch, Knippertz, and
  Corsmeier]{Pantillon_etal_2018}
Florian Pantillon, Sebastian Lerch, Peter Knippertz, and Ulrich Corsmeier.
\newblock Forecasting wind gusts in winter storms using a calibrated
  convection-permitting ensemble.
\newblock \emph{Quarterly Journal of the Royal Meteorological Society},
  144\penalty0 (715):\penalty0 1864--1881, 2018.
\newblock \doi{10.1002/qj.3380}.

\bibitem[Peyr{\'e} and Cuturi(2019)]{peyre2020computationaloptimaltransport}
Gabriel Peyr{\'e} and Marco Cuturi.
\newblock Computational optimal transport: With applications to data science.
\newblock \emph{Foundations and Trends in Machine Learning}, 11\penalty0
  (5--6):\penalty0 355--607, 2019.
\newblock \doi{10.1561/2200000073}.

\bibitem[Rasp and Lerch(2018)]{Rasp_Lerch_2018}
Stephan Rasp and Sebastian Lerch.
\newblock Neural networks for postprocessing ensemble weather forecasts.
\newblock \emph{Monthly Weather Review}, 146\penalty0 (11):\penalty0
  3885--3900, 2018.
\newblock \doi{10.1175/MWR-D-18-0187.1}.

\bibitem[Sallis et~al.(2011)Sallis, Claster, and Hern{\'a}ndez]{SALLIS20111337}
P.~J. Sallis, W.~Claster, and S.~Hern{\'a}ndez.
\newblock A machine-learning algorithm for wind gust prediction.
\newblock \emph{Computers \& Geosciences}, 37\penalty0 (9):\penalty0
  1337--1344, 2011.
\newblock \doi{10.1016/j.cageo.2011.03.004}.

\bibitem[Schulz and Lerch(2022)]{Schulz_and_Lerch_2022}
Benedikt Schulz and Sebastian Lerch.
\newblock Machine learning methods for postprocessing ensemble forecasts of
  wind gusts: A systematic comparison.
\newblock \emph{Monthly Weather Review}, 150\penalty0 (1):\penalty0 235--257,
  2022.
\newblock \doi{10.1175/MWR-D-21-0150.1}.

\bibitem[Sheridan(2018)]{asr-15-159-2018}
P.~Sheridan.
\newblock Current gust forecasting techniques, developments and challenges.
\newblock \emph{Advances in Science and Research}, 15:\penalty0 159--172, 2018.
\newblock \doi{10.5194/asr-15-159-2018}.

\bibitem[Taillardat et~al.(2016)Taillardat, Mestre, Zamo, and
  Naveau]{Taillardat_et_al_2016}
Maxime Taillardat, Olivier Mestre, Micha{\"e}l Zamo, and Philippe Naveau.
\newblock Calibrated ensemble forecasts using quantile regression forests and
  ensemble model output statistics.
\newblock \emph{Monthly Weather Review}, 144\penalty0 (6):\penalty0 2375--2393,
  2016.
\newblock \doi{10.1175/MWR-D-15-0260.1}.

\bibitem[Van~Schaeybroeck and Vannitsem(2015)]{Schaeybroeck_Vannitsem_2015}
Bert Van~Schaeybroeck and St{\'e}phane Vannitsem.
\newblock Ensemble post-processing using member-by-member approaches:
  theoretical aspects.
\newblock \emph{Quarterly Journal of the Royal Meteorological Society},
  141\penalty0 (688):\penalty0 807--818, 2015.
\newblock \doi{10.1002/qj.2397}.

\bibitem[Vannitsem et~al.(2018)Vannitsem, Wilks, and Messner]{Vannitsem2018}
St{\'e}phane Vannitsem, Daniel~S. Wilks, and Jakob~W. Messner, editors.
\newblock \emph{Statistical Postprocessing of Ensemble Forecasts}.
\newblock Elsevier, Amsterdam, 2018.

\bibitem[Vannitsem et~al.(2021)Vannitsem, Bremnes, Demaeyer, Evans, Flowerdew,
  Hemri, Lerch, Roberts, Theis, Atencia, Ben~Bouall{\`e}gue, Bhend, Dabernig,
  De~Cruz, Hieta, Mestre, Moret, Odak~Plenkovi{\'c}, Schmeits, Taillardat,
  Van~den Bergh, Van~Schaeybroeck, Whan, and Ylhaisi]{Vannitsem_etal_2021}
St{\'e}phane Vannitsem, John~Bj{\o}rnar Bremnes, Jonathan Demaeyer, Gavin~R.
  Evans, Jonathan Flowerdew, Stephan Hemri, Sebastian Lerch, Nigel Roberts,
  Susanne Theis, Aitor Atencia, Zied Ben~Bouall{\`e}gue, Jonas Bhend, Markus
  Dabernig, Lesley De~Cruz, Leila Hieta, Olivier Mestre, Lionel Moret, Iris
  Odak~Plenkovi{\'c}, Maurice Schmeits, Maxime Taillardat, Joris Van~den Bergh,
  Bert Van~Schaeybroeck, Kirien Whan, and Jussi Ylhaisi.
\newblock Statistical postprocessing for weather forecasts: Review, challenges,
  and avenues in a big data world.
\newblock \emph{Bulletin of the American Meteorological Society}, 102\penalty0
  (3):\penalty0 E681--E699, 2021.
\newblock \doi{10.1175/BAMS-D-19-0308.1}.

\bibitem[Wang et~al.(2020)Wang, Zhang, Mao, and Wan]{WANG2020104198}
Hao Wang, Yi-Ming Zhang, Jian-Xiao Mao, and Hua-Ping Wan.
\newblock A probabilistic approach for short-term prediction of wind gust speed
  using ensemble learning.
\newblock \emph{Journal of Wind Engineering and Industrial Aerodynamics},
  202:\penalty0 104198, 2020.
\newblock \doi{10.1016/j.jweia.2020.104198}.

\bibitem[Xiao et~al.(2023)Xiao, Wang, Zheng, Zheng, Zhuang, Wang, and
  Gao]{xiaoConvectivegustNowcastingBased2023a}
H.~Xiao, Y.~Wang, Y.~Zheng, Y.~Zheng, X.~Zhuang, H.~Wang, and M.~Gao.
\newblock Convective-gust nowcasting based on radar reflectivity and a deep
  learning algorithm.
\newblock \emph{Geoscientific Model Development}, 16\penalty0 (12):\penalty0
  3611--3628, 2023.
\newblock \doi{10.5194/gmd-16-3611-2023}.

\bibitem[Yang et~al.(2018)Yang, Han, Chen, and
  Meng]{yangThunderstormGaleIdentification2018}
Lu~Yang, Feng Han, Mingxuan Chen, and Jinping Meng.
\newblock Thunderstorm gale identification method based on support vector
  machine.
\newblock \emph{Journal of Applied Meteorological Science}, 29\penalty0
  (6):\penalty0 680--689, 2018.
\newblock \doi{10.11898/1001-7313.20180604}.

\bibitem[Yang et~al.(2017)Yang, Sun, Lu, and
  Zhang]{yangEnvironmentalCharacteristicsSevere2017}
X.~L. Yang, J.~Sun, R.~Lu, and X.~Zhang.
\newblock Environmental characteristics of severe convective wind over {South
  China}.
\newblock \emph{Meteorological Monthly}, 43\penalty0 (7):\penalty0 769--780,
  2017.

\bibitem[Zhang et~al.(2025)Zhang, Zheng, Zhang, Sheng, Lu, and
  Feng]{zhangTGNetIntelligentIdentification2025}
X.~Zhang, Y.~Zheng, H.~Zhang, J.~Sheng, B.~Lu, and S.~Feng.
\newblock {TGNet}: Intelligent identification of thunderstorm wind gusts using
  multimodal fusion.
\newblock \emph{Advances in Atmospheric Sciences}, 42\penalty0 (1):\penalty0
  146--164, 2025.
\newblock \doi{10.1007/s00376-024-3308-6}.

\end{thebibliography}

\clearpage
\appendix
\setcounter{section}{0}
\setcounter{figure}{0}
\setcounter{table}{0}
\setcounter{equation}{0}
\renewcommand{\thesection}{S\arabic{section}}
\renewcommand{\thefigure}{S\arabic{figure}}
\renewcommand{\thetable}{S\arabic{table}}
\renewcommand{\theequation}{S\arabic{equation}}
\renewcommand{\theHsection}{S\arabic{section}}
\renewcommand{\theHfigure}{S\arabic{figure}}
\renewcommand{\theHtable}{S\arabic{table}}
\renewcommand{\theHequation}{S\arabic{equation}}

\begin{center}
{\LARGE Supplementary Material}
\end{center}
\vspace{1em}

\section{Spatial pattern of lagged correlations}
\label{sec:S1}

\begin{figure}
 \centering
        \includegraphics[width=0.9\textwidth]{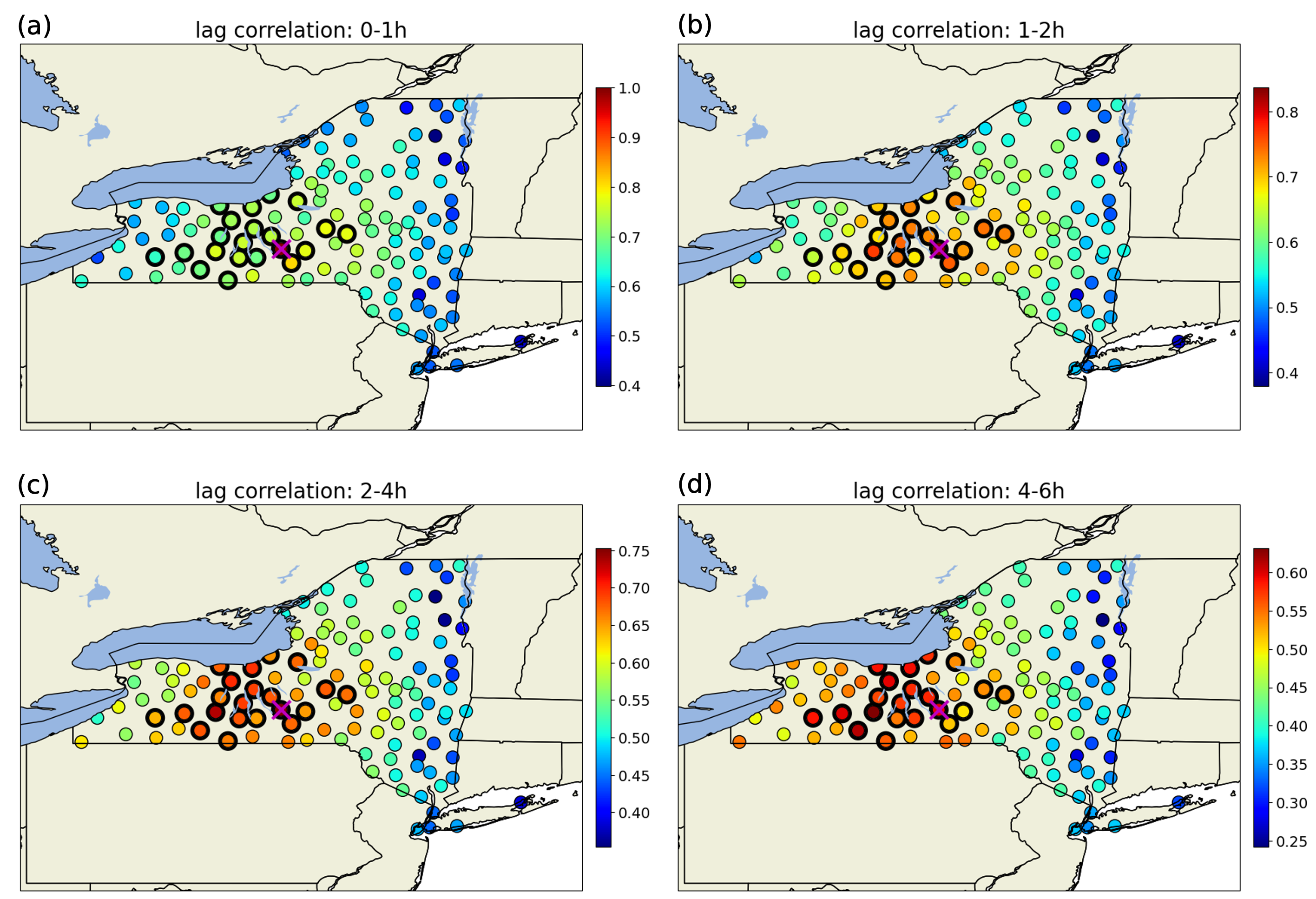}
 \caption{Maps of the lagged correlation of 10-m wind gusts with respect to the Gorton (GORT) station, which is marked by a magenta cross. The top-left, top-right, bottom-left, and bottom-right panels correspond to lags of 0--1, 1--2, 2--4, and 4--6~h, respectively. In each panel, the correlations are averaged over the corresponding lag window. The 20 selected neighboring stations are highlighted by thick black circles. Gust statistics are computed from the 2021--2022 training period. Please note that the color scales differ among the panels.}
\label{S1}
\end{figure}

As discussed in Section~\ref{sec:features} of the main text, wind-gust observations from the 20 most relevant neighboring stations are included as predictors for each target station. These stations are identified based on lagged temporal correlations, which are calculated from the complete 5-min wind-gust records at all 122 NYSM stations during 2021--2022. Figure~\ref{S1} shows maps of the lagged correlations for the Gorton (GORT) station, together with the 20 neighboring stations selected using the procedure described in Section~\ref{sec:features}.

As expected, at lags of 0--1~h, the highest correlations are concentrated near the target station. As the lag increases, the spatial pattern of the correlation becomes more diffuse and extends farther across the surrounding stations, with a noticeable westward shift. This shift is particularly evident at lags of 4--6~h, when the station exhibiting the highest correlation is no longer the target station itself, but a station located to its west. In other words, stations upwind of the target station, which are generally located to its west, provide useful predictive information for wind-gust forecasts at lead times of several hours.

\section{Sensitivity of TabPFN performance to the in-context sample size}
\label{sec:S2}

\begin{figure}
 \centering
        \includegraphics[width=0.9\textwidth]{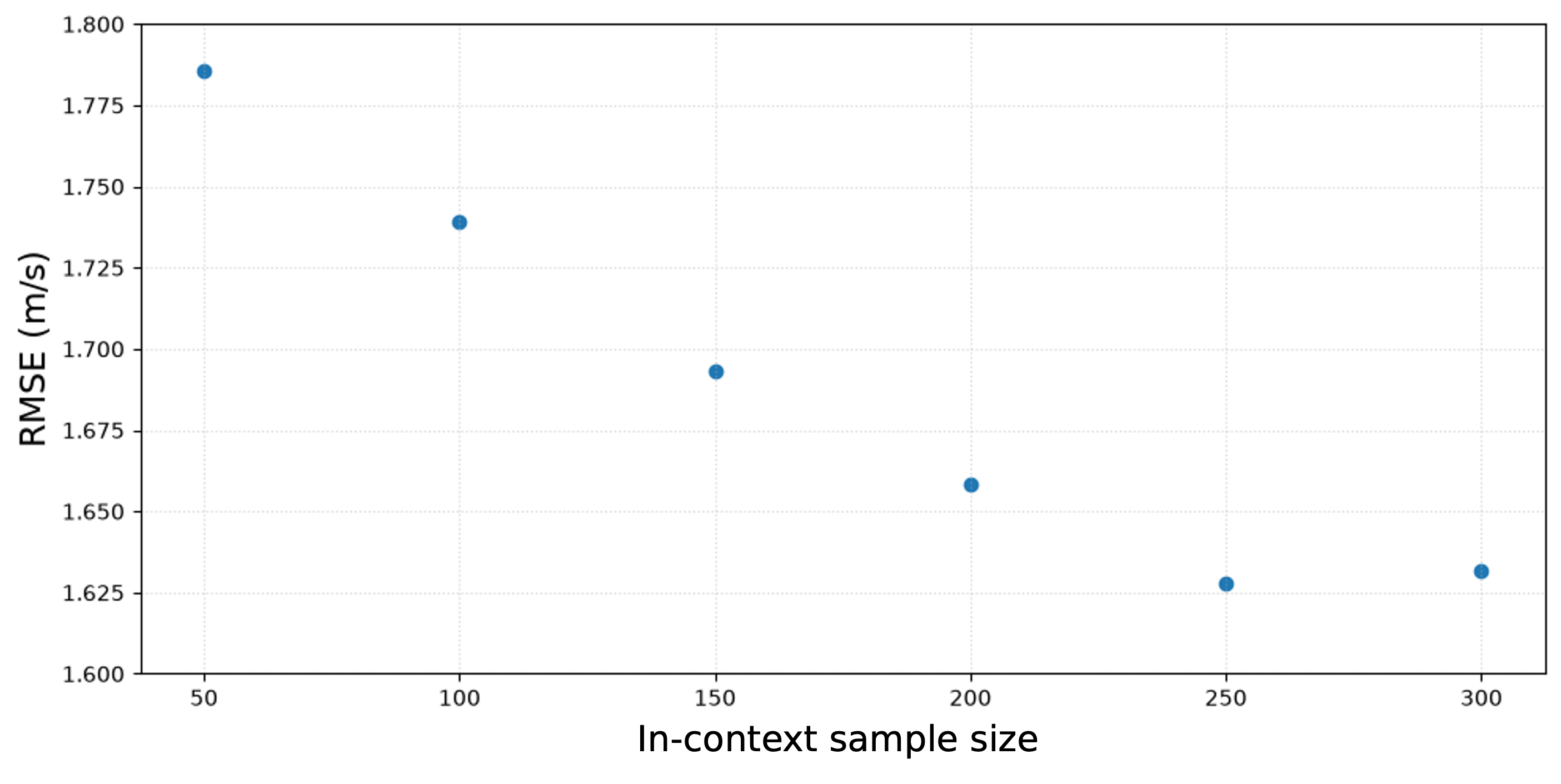}
 \caption{RMSE of TabPFN-Hybrid gust nowcasts at the Voorheesville (VOOR) station as a function of in-context sample size. The RMSE values are averaged over all lead times of the 6-h forecast window and computed for the 2023 test period.}
\label{S2}
\end{figure}

To determine an appropriate in-context sample size for TabPFN across all 122 stations, we first examined the sensitivity of model performance to the number of in-context samples for a single-station nowcasting task. Using the Voorheesville (VOOR) station as an example, Figure~\ref{S2} shows that the mean RMSE over the 6-h nowcasting period decreases nearly linearly as the number of in-context samples increases from 50 to 250. Beyond 250 samples, the improvement plateaus. Thus, approximately 200--250 samples per station provide a reasonable balance between predictive performance and sample size.

If each station required an independent set of 200--250 samples, approximately 24,000--30,000 samples would be needed for all 122 stations. However, observations across stations are spatially and temporally correlated. Hence, the effective information gained from additional samples is smaller than would be expected if the stations were independent. In practice, we find that the performance gain becomes marginal once the total in-context sample size exceeds approximately 15000. In the present study, a total of 17498 in-context samples were selected. This choice provides adequate representation across all stations and gust bins, while keeping the computational cost manageable. The selection of the in-context samples is described in Section~\ref{sec:incontext} of the main text.

\section{Demonstration of the Kantorovich distance and log bias ratio}
\label{sec:S3}

\begin{figure}
 \centering
        \includegraphics[width=0.9\textwidth]{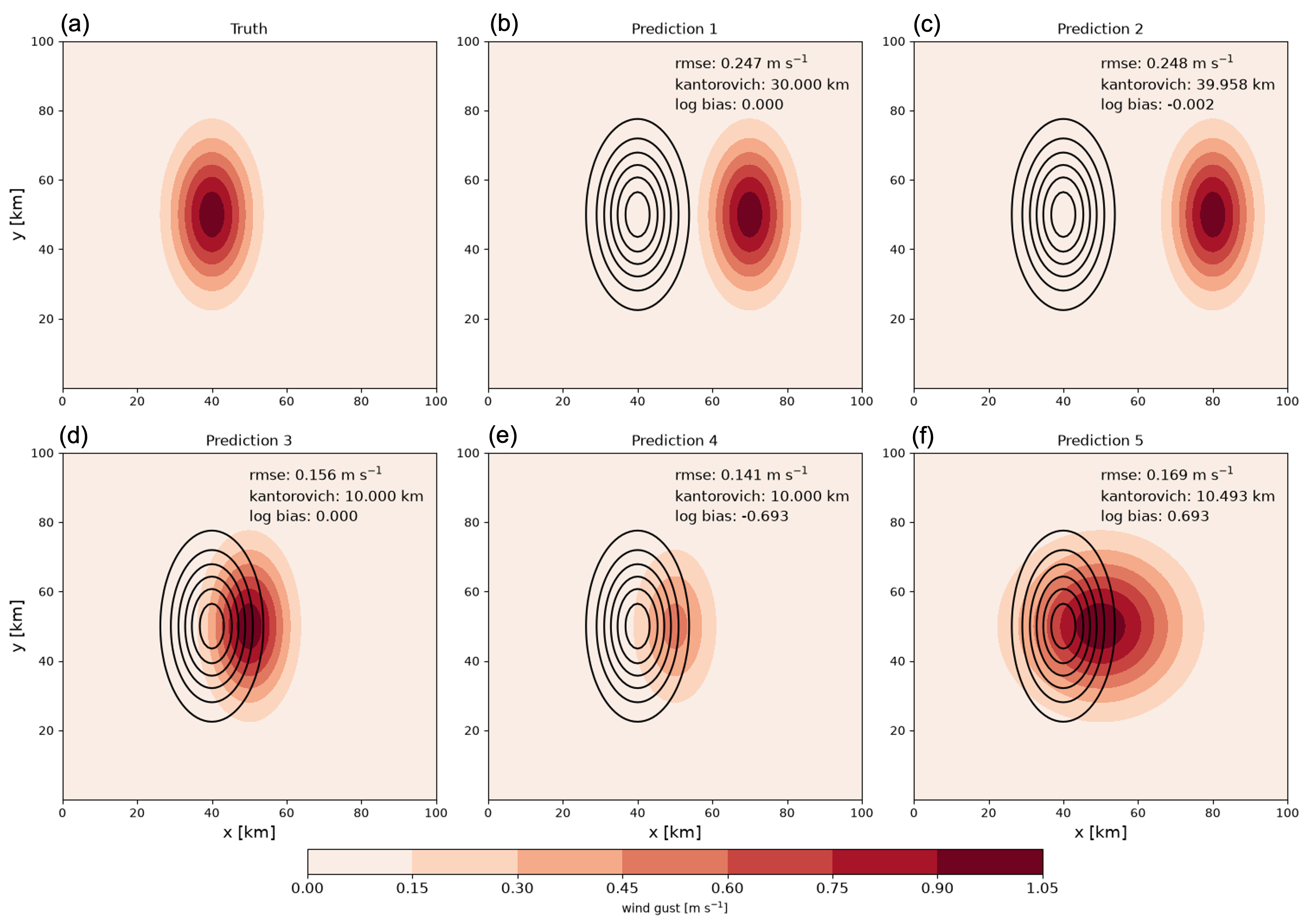}
 \caption{Synthetic example illustrating how RMSE, Kantorovich distance, and log bias ratio respond to displacement and magnitude errors on a 100~km $\times$ 100~km domain. (a) Observed (truth) gust field. (b) Prediction~1: the observed field displaced 30~km eastward. (c) Prediction~2: the observed field displaced 40~km eastward. (d) Prediction~3: the observed field displaced 10~km eastward. (e) Prediction~4: displaced 10~km eastward, but with half the gust magnitude. (f) Prediction~5: displaced 10~km eastward, but with a broader gust distribution. The black contours in (b)--(f) represent the observed field. The RMSE, Kantorovich distance, and log bias ratio of each prediction are given in the upper-right corner of each panel.}
\label{S3}
\end{figure}

In this section, we use a synthetic example to demonstrate how the Kantorovich distance and log bias ratio jointly quantify displacement and magnitude errors (Figure~\ref{S3}). The observed (truth) field is shown in Figure~\ref{S3}a. Prediction~1 (Figure~\ref{S3}b) reproduces the observed gust distribution and magnitude, but is displaced 30~km eastward. Its RMSE is 0.247~m~s$^{-1}$. The Kantorovich distance is 30.0~km, which precisely reflects the actual displacement, whereas the log bias ratio is zero, indicating no error in the domain-integrated gust magnitude.

Prediction~2 (Figure~\ref{S3}c) is displaced further eastward by 40 km. Because RMSE only captures the point-wise error, the RMSE value is the same as Prediction~1 (0.248~m~s$^{-1}$); in other words, RMSE fails to distinguish the larger displacement error. In contrast, the Kantorovich distance increases to 39.958~km, precisely capturing the larger eastward displacement in the gust distribution, whereas the log bias ratio (-0.002) remains close to zero.

Prediction~3 and Prediction~4 (Figure~\ref{S3}d,e) both have an eastward displacement by 10 km, but Prediction~4 underestimates the gust magnitude by half, whereas Prediction~3 has no magnitude error. Importantly, the RMSE of Prediction~4 is smaller (0.141~m~s$^{-1}$) than Prediction~3 (0.156~m~s$^{-1}$), even though the prediction field is both misplaced and underestimated. This is because the weaker gusts of Prediction~4 happen to better match the observations in the weak-wind regions, indicating that RMSE cannot distinguish the displacement error and magnitude error in this case. On the other hand, the Kantorovich distance of both predictions are identical (10 km), since the normalized predicted distributions are the same. However, the log bias ratio of Prediction~4 is strongly negative ($-0.693$, i.e., $\log 0.5$) due to the underestimated integrated gust magnitude, whereas the log bias ratio of Prediction~3 is zero as it does not have magnitude error.

Prediction~5 (Figure~\ref{S3}f) also has an eastward displacement by 10 km, but with a much broader distribution. Compared to Prediction~3, the RMSE is slightly larger (0.169~m~s$^{-1}$). On the other hand, both the Kantorovich distance (10.493 km) and log bias ratio (0.693) increase compared to Prediction~3, reflecting a larger distribution error and an overestimation of the domain integrated gust magnitude.

Together, these examples demonstrate that the Kantorovich distance and log bias ratio complement each other. The former quantifies discrepancies in the spatial distribution, including displacement, whereas the latter measures errors in the domain-integrated gust magnitude. Thus, their combination provides a more informative assessment of forecast errors than RMSE alone.

\section{Verification of additional extreme wind-gust events}
\label{sec:S4}

\begin{figure}
 \centering
        \includegraphics[width=0.9\textwidth]{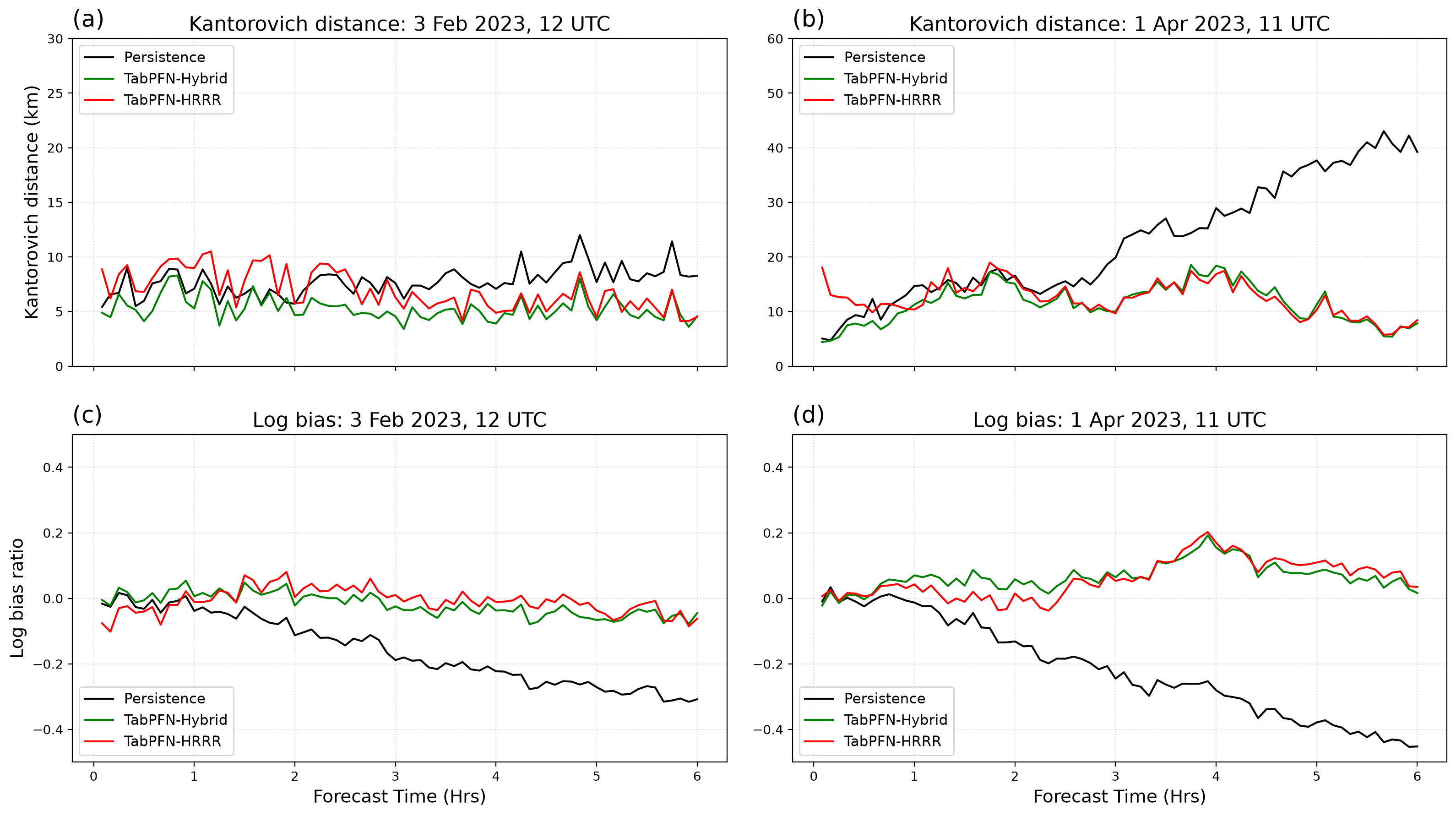}
 \caption{Time series of (a, b) the Kantorovich distance and (c, d) the log bias ratio between the predicted and observed 10-m wind-gust fields over the 122 NYSM stations. The left and right panels correspond to the 3 February 2023 event (initialized at 12~UTC) and the 1 April 2023 event (initialized at 11~UTC), respectively. The black, red, and green lines represent Persistence, TabPFN-HRRR, and TabPFN-Hybrid, respectively. Please note that the ordinate limits of (a) and (b) differ.}
\label{S4}
\end{figure}

In addition to the 26 March 2023 event discussed in Section~\ref{sec:spatialverif} of the main text, Figure~\ref{S4} presents two additional extreme wind-gust events, initialized at 12~UTC on 3 February 2023 and at 11~UTC on 1 April 2023. For both events, the log bias ratio of Persistence becomes increasingly negative after approximately 1--2~h, reaching approximately $-0.3$ (3 February) and $-0.45$ (1 April) by 6~h. In contrast, the log bias ratios of TabPFN-HRRR and TabPFN-Hybrid remain within $\pm 0.2$ throughout the forecast window (Figures~\ref{S4}c,d). For the 1 April event, the Kantorovich distance of Persistence increases to approximately 40~km by 6~h, whereas those of the two TabPFN-based approaches remain below approximately 20~km (Figure~\ref{S4}b). For the 3 February event, the differences in Kantorovich distance are smaller; nonetheless, TabPFN-Hybrid generally yields the lowest values (Figure~\ref{S4}a). In other words, both TabPFN-based approaches capture the spatial evolution of the gust events.

The performance of TabPFN-HRRR is comparable to that of TabPFN-Hybrid at longer lead times. However, TabPFN-HRRR generally has larger Kantorovich distances at short lead times; during the early lead times of both events, its Kantorovich distance often exceeds even that of Persistence. This is likely because TabPFN-HRRR does not have access to recent surface observations. This behavior is consistent with that observed for the 26 March 2023 event and further demonstrates the advantage of incorporating both surface observations and forward-looking model guidance within the hybrid framework.

\section{Sensitivity to HRRR initialization time}
\label{sec:S5}

\begin{figure}
 \centering
        \includegraphics[width=0.9\textwidth]{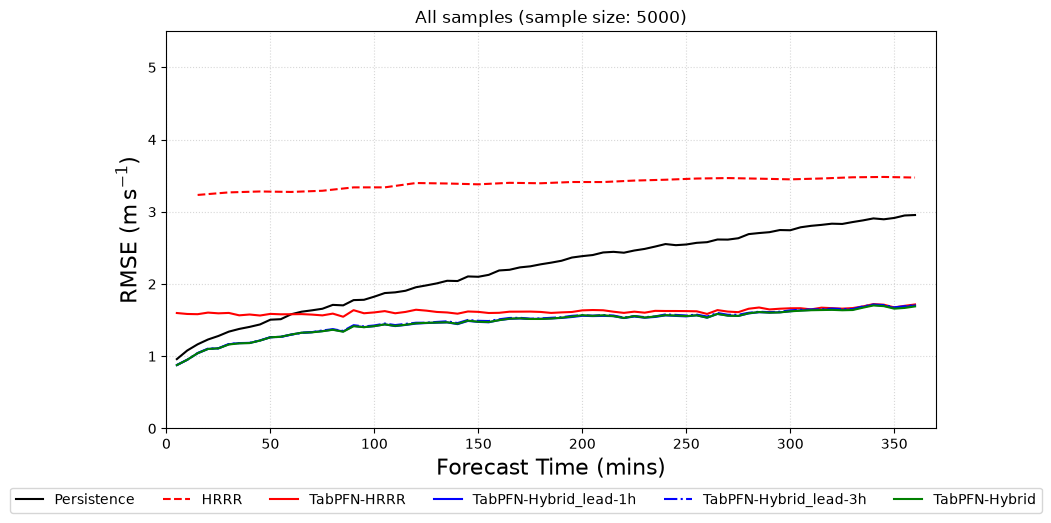}
 \caption{RMSE of the different approaches as a function of lead time for 6-h wind-gust prediction using 5000 randomly selected samples across all 122 stations in 2023. The black, dashed red, solid red, solid blue, dashed blue, and green lines correspond to Persistence, HRRR, TabPFN-HRRR, TabPFN-Hybrid with HRRR initialized 1-hour earlier, 3-hour earlier, and the original TabPFN-Hybrid, respectively. }
\label{S5}
\end{figure}

The TabPFN-Hybrid configuration presented in Section~\ref{sec:results} represents an ideal scenario in which HRRR forecasts initialized at the current forecast cycle are available at the time of prediction. In operational settings, however, the latest HRRR forecasts may not yet be available because of the delay in HRRR data delivery. To evaluate the sensitivity of TabPFN-Hybrid performance to the HRRR initialization time, Fig. \ref{S5} compares the RMSE time series from three experiments using HRRR gust potential forecasts initialized at the current cycle (0-h lead; the original TabPFN-Hybrid), initialized 1 hour earlier, and initialized 3 hours earlier, respectively. The results show that the three configurations exhibit nearly identical RMSE throughout the six-hour nowcasting window, indicating that the performance of TabPFN-Hybrid is largely insensitive to the HRRR initialization time. This behavior is consistent with the nearly constant RMSE curve of TabPFN-HRRR, which demonstrate that statistical post-processing of HRRR can achieve very stable forecast performance across long lead times. These findings suggest that the proposed hybrid approach can accommodate the most recently available HRRR forecasts, even when they were initialized several hours earlier, with minimal degradation in forecast performance, thereby improving its practicality for operational applications.

\end{document}